\documentclass[aps,prl,reprint,superscriptaddress,amsmath,amssymb,
               longbibliography,nofootinbib,floatfix]{revtex4-2}
\usepackage[T1]{fontenc}
\usepackage{microtype}

\usepackage{tikz}
\usetikzlibrary{arrows.meta,decorations.pathmorphing,decorations.markings}
\usepackage[hidelinks,pdfencoding=auto,
  pdftitle={Why 4D? -- anomaly constraints and implications to fundamental gauge group}]{hyperref}

\newcommand{\beq}{\begin{equation}}  \newcommand{\eeq}{\end{equation}}
\newcommand{\bef}{\begin{figure}}    \newcommand{\eef}{\end{figure}}
\newcommand{\bec}{\begin{center}}    \newcommand{\eec}{\end{center}}

\newcommand{\laq}[1]{\label{eq:#1}}
\newcommand{\eq}[1]{\eqref{eq:#1}}
\newcommand{\Eq}[1]{Eq.~\eq{#1}}

\newcommand{\lac}[1]{\label{sec:#1}}
\newcommand{\Sec}[1]{Sec.~\ref{sec:#1}}
\newcommand{\AND}{~{\rm and}~}       
\newcommand{\SU}{\mathrm{SU}}        \newcommand{\SO}{\mathrm{SO}}
\newcommand{\U}{\mathrm{U}}
\newcommand{\tr}{\mathrm{tr}}        \newcommand{\diag}{\mathrm{diag}}
\let\OptLettJournal\ol
\renewcommand{\ol}{\relax\ifmmode\expandafter\overline\else\OptLettJournal\fi}

\newcommand{\Spin}{\mathrm{Spin}}

\newcommand{\G}{\Spin(10)}
\newcommand{\rep}{\mathbf{16}}

\newcommand{\Z}{\mathbb Z}

\newcommand{\dd}{\mathrm d}

\begin{document}
\setcounter{secnumdepth}{2}

\title{Why 4D? Anomaly Cancellation and Grand Unification}
 \author{Wen Yin}
\affiliation{Department of Physics, Tokyo Metropolitan University, Minami-Osawa, Hachioji-shi, Tokyo 192-0397, Japan}

\begin{abstract}
In superstring theory, cancellation of the worldsheet Weyl
anomaly fixes the critical dimension at ten. In this Letter,
we study what the observed charges of the quarks and leptons
imply for the dimensionality of spacetime. We show that if
the Weyl fermions of a Standard Model (SM) generation have the
same chirality, they cancel their pure hypercharge anomaly
only in four dimensions (4D). If we choose the chirality
of each SM multiplet independently and allow Green--Schwarz
fields, anomaly cancellation in the SM need not single out 4D.
Requiring anomaly cancellation to single out 4D then constrains grand unification. Among the minimal $SU(5)$, $SO(10)$ and $E_6$ models with three generations, we find that only $SO(10)$ singles out 4D through the cancellation of local and global anomalies, even in the presence of Green--Schwarz fields.
\end{abstract}
\maketitle
\setlength{\abovedisplayskip}{8pt plus 2pt minus 4pt}
\setlength{\belowdisplayskip}{\abovedisplayskip}

\section{Introduction}\lac{intro}

Why 4D? In superstring
theory, the critical dimension is ten. This follows from
the requirement that the worldsheet Weyl anomaly cancel,
since Weyl symmetry is a gauge symmetry~\cite{Polchinski:1998rr}.
In this paper, we adopt a similar idea to explain why
the dimension of flat spacetime is $D=4$.
By studying quantum anomalies in different spacetime
dimensions, we would like to identify a gauge group $G$
containing the Standard Model (SM) gauge group such that
the theory is consistent only in 4D. If 4D is not an
accident, the dimensionality of our spacetime may itself
tell us something about the underlying gauge theory.

First, we consider the three generations of SM fermions with
gauge group $G_{\rm SM}=[\SU(3)\times\SU(2)\times\U(1)]/\Z_6$.
We take all the Weyl fermions to have the same spacetime
chirality (A1 in Table. \ref{tab:1}). Interestingly, if we introduce only the SM
gauge fields (A2 in Table. \ref{tab:1}),
we find that 4D already follows from the
cancellation of the pure hypercharge anomaly
alone. In 4D this is the familiar $\U(1)_{Y}^3$ anomaly.

However, in gauging a symmetry we may introduce $p$-form
gauge fields (GS fields) via the Green--Schwarz
(GS) mechanism~\cite{Green:1984sg,Alvarez-Gaume:2022aak}.
In 6D, a GS field can cancel the pure hypercharge anomaly.
Moreover, charge conjugation reverses chirality in $D=4k$ but
preserves it in $D=4k +2$ with natual number of $k$~\cite{Borghini:2001sa}. Thus the 4D
assignment does not uniquely fix the chiralities in other
dimensions. If we choose the chirality of each SM multiplet
independently, the gauge and gravitational anomalies can
cancel in 2D with three SM singlets. This motivates us to study
how the SM gauge group and its fermions fit into a larger
gauge group and its multiplets.

In a grand unified theory (GUT)~\cite{Georgi:1974sy}, a heavy
gauge boson can turn a quark into a lepton without changing
its spacetime chirality. In addition, a GS field can shift under
a non-Abelian gauge transformation. The unified gauge symmetry
constrains its couplings to the SM gauge bosons. Thus the conditions
for anomaly cancellation in different spacetime dimensions become
more stringent. Requiring anomaly cancellation to single out 4D
may then select a particular unified gauge theory.

In $\SU(5)$, the quarks and leptons of one generation
belong to two multiplets, a $\mathbf{10}$ and a
$\ol{\mathbf5}$. In $\G$ and $E_6$, they fit into a
single $\rep$ and a single $\mathbf{27}$, respectively.
Among these three assignments, we find that only the model
with three $\rep$'s of $\G$ singles~out~4D.

Let us also mention some related work.
In string cosmology, Brandenberger and Vafa~\cite{Brandenberger:1988aj}
studied the number of spatial dimensions that grow large.
More recently, the criticality of gauge interactions was shown
to favor four large spacetime dimensions while stabilizing
the extra dimensions at a small size~\cite{Yin:2026cte}.
In particle physics,
anomaly cancellation has been used to constrain the
hypercharges in 4D~\cite{Geng:1989tcu,Minahan:1989vd,Yin:2018qcs} and
the number of generations in 6D~\cite{Dobrescu:2001ae}.
Borghini, Gouverneur and Tytgat~\cite{Borghini:2001sa}
studied GUTs in higher dimensions, allowing the $\mathbf{10}$
and $\ol{\mathbf5}$ to have independent chiralities in 6D.
For $\SU(n-1)$ in $2n$ dimensions,
Okubo et al.~\cite{Okubo:1987dj} showed the absence of a
global gauge anomaly for $n\geq3$ if the fermions satisfy
$\tr F^{n+1}=0$. For the $\mathbf{10}\oplus\ol{\mathbf5}$
in 12D, which is the one case we study, $\tr F^7\ne0$, so this condition does not hold.
In this case, the GS mechanism can cancel the local anomaly but we show that global anomaly exclude it.
To our knowledge, so far there is no study for constraining the gauge theory by singling out $4D$. 
In the following we take the three generations of the Weyl fermion and their SM
charges as input, and seek to constrain both $D$ and $G$.
Since we consider Weyl fermions, we restrict ourselves to even $D$.

\section{Selecting 4D from the SM anomaly with Assumptions}\lac{sm}

As a warm-up, let us consider the SM with $G_{\rm SM}$
under the two conditions in Table~\ref{tab:1}.
We will relax both conditions below.

\newcounter{smassumption}
\setcounter{smassumption}{0}
\renewcommand{\thesmassumption}{A\arabic{smassumption}}
\newcommand{\smassumptionrow}[1]{%
  \refstepcounter{smassumption}\label{ass:sm-#1}%
  \thesmassumption}
\begin{table}[tb]
\caption{Assumptions for the SM analysis but removed by GUT selection.}
\label{tab:1}
\begin{ruledtabular}
\begin{tabular}{@{}l@{\hspace{.75em}}p{\dimexpr\columnwidth-2.55em\relax}@{}}
\smassumptionrow{chirality} & The fermions have the same chirality in any dimension. \\
\smassumptionrow{no-gs} & We do not introduce GS fields.%
\end{tabular}
\end{ruledtabular}
\end{table}

\bef[tb]
\centering
\begin{tikzpicture}[x=1pt,y=1pt,
    fermion/.style={line width=.63pt,postaction=decorate,
       decoration={markings,mark=at position .54 with {\arrow{Stealth[length=4pt,width=3.4pt]}}}},
    boson/.style={line width=.57pt,decorate,
       decoration={snake,amplitude=1.05pt,segment length=4.1pt,post length=.3pt}}]
\foreach \legs/\dimlabel/\cx/\csum in
  {3/4/0/{C_3=0},4/6/80/{C_4=2280},5/8/160/{C_5=4320}}{
  \begin{scope}[shift={(\cx,0)}]
  \foreach \j in {1,...,\legs}{
    \pgfmathsetmacro{\ang}{90+360*(\j-1)/\legs}
    \draw[fermion] (\ang:17pt) -- ({\ang+360/\legs}:17pt);
    \ifnum\j=1
       \fill (90:17pt) circle (1.9pt);
       \node[above,font=\footnotesize,inner sep=2.7pt] at (90:17pt) {\(J_Q^\mu\)};
    \else
       \draw[boson] (\ang:17pt) -- (\ang:34pt);
    \fi
  }
  \node[font=\footnotesize] at (0,-41) {\(\dimlabel\mathrm{D}\)\quad\(\csum\)};
  \end{scope}
}
\end{tikzpicture}
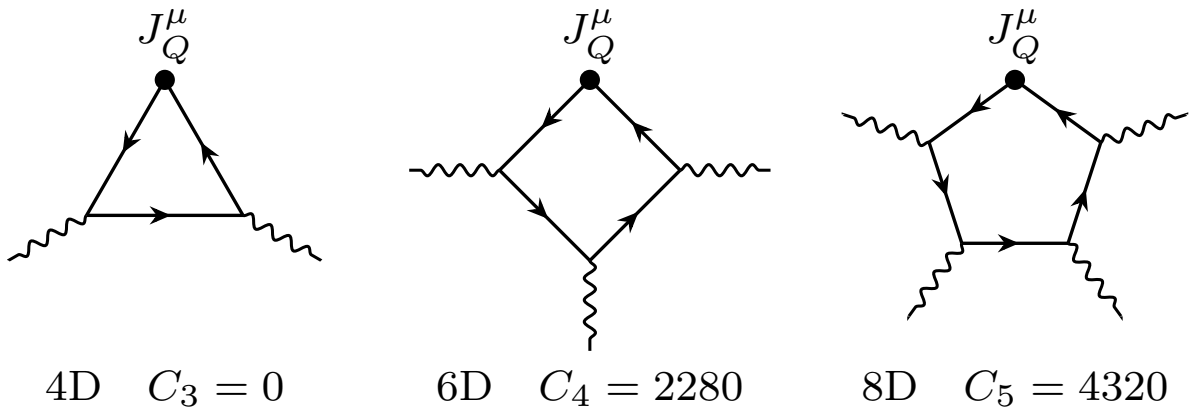
\caption{The hypercharge anomaly in 4D, 6D and 8D. The dot denotes
the current insertion and the wavy lines denote external gauge
bosons. The same quarks and leptons run in each loop. }
\label{fig:loops}
\eef

The simplest way to show this is to calculate the hypercharge anomaly in $D$
dimensions for one generation of Weyl fermions. Under $\SU(3)_c\times\SU(2)_L
\times\U(1)_Y$, they transform as
\beq\laq{sm}
\begin{aligned}
 F_{\rm SM}={}&(\mathbf3,\mathbf2)_{1}
 \oplus(\ol{\mathbf3},\mathbf1)_{-4}
 \oplus(\ol{\mathbf3},\mathbf1)_{2}\\
 &\oplus(\mathbf1,\mathbf2)_{-3}
 \oplus(\mathbf1,\mathbf1)_{6}.
\end{aligned}
\eeq
The subscripts denote $Q\equiv 6Y,$ where $Y$ is the
conventional hypercharge. We rescale the $\U(1)_Y$ coupling
accordingly.

Consider the divergence of the hypercharge current in a
background gauge field. By Lorentz invariance, the fermion loop involves the trace
\beq
 \tr(\gamma_*\gamma^{\mu_1}\cdots\gamma^{\mu_{D}})
 \propto \epsilon^{\mu_1\ldots\mu_{D}} .
\eeq
It takes $D/2$ field strengths to saturate the $D$ indices.
Counting the current insertion, we have $D/2+1$ vertices, each
of which gives a factor $Q$ (Fig.~\ref{fig:loops}).
Under $\delta A_Y=\dd\alpha$, the pure hypercharge
anomaly for one generation gives the following variation of
the fermion determinant $Z_{\rm f}$~\cite{Frampton:1983nr,Alvarez-Gaume:2022aak},
\beq\laq{ward}
 \delta_\alpha\log Z_{\rm f}
 =\frac{i\,C_{D/2+1}}{(D/2+1)!}\int\alpha
       \left(\frac{F_Y}{2\pi}\right)^{D/2},
\eeq
up to the overall chirality sign. Here 
\beq\laq{Y}
 C_{r}=\sum_f Q_f^r
 =6+3(-4)^r+3\cdot2^r+2(-3)^r+6^r.
\eeq
$A_Y$ couples to $Q$, and $F_Y=\dd A_Y$.
Products of forms denote wedge products.

For $r=3$, the sum in \Eq{Y} vanishes. For even \(r\), every term
is positive.
For odd \(r\geq5\),
the $ (\mathbf1,\mathbf1)_{6}$ contribution alone outweighs both negative terms,
since \(6^r>3\cdot4^r+2\cdot3^r\). Thus, given the assumptions Table. \ref{tab:1}, \beq\laq{four}
\boxed{ C_{D/2+1}=0\quad\Longleftrightarrow\quad D=4.}
\eeq
 Identical generations simply multiply \(C_r\) by their number and do not change the conclusion.  

For the observed SM fermion content, this conclusion depends
on assumptions A1 and A2 in Table~\ref{tab:1}.
If we relax A1 in 2D, for instance, we count each multiplet
with a plus or minus sign according to its chirality. For three
generations, we can choose the chiralities so that the signed
multiplicities, in the order of \Eq{sm}, are
\beq
 (1,-1,-1,-3,3).
\eeq
The color and weak anomalies vanish since $2-1-1=0$ and
$3-3=0$, respectively. For hypercharge we obtain
$6-48-12-54+108=0$. The mixed gauge anomalies vanish since
the non-Abelian generators are traceless. Three SM singlets
of positive chirality also cancel the pure gravitational anomaly.

Even if the chiralities are the same, A2 may be too strong.
In gauging a symmetry, we can also introduce GS fields.
In 6D, for instance, the
box diagram gives a variation proportional to
\(\int\alpha F_Y^3\). For a two-form field \(B\) transforming
as \(\delta B=-\alpha F_Y\), we have
\beq\laq{gsY}
 \delta\!\int B\wedge F_Y^2=-\int\alpha F_Y^3 .
\eeq
By choosing the coefficient of this interaction appropriately,
we can cancel the pure hypercharge anomaly~\cite{Green:1984sg,Dobrescu:2001ae}.

In 4D, even without assuming a GUT, the quantized hypercharge
assignment may follow from anomaly cancellation~\cite{Geng:1989tcu,Minahan:1989vd,Yin:2018qcs}.
Here, however, we cannot together explain the quantization in 4D and why 4D.

\section{\texorpdfstring{Removing assumptions through grand unification}{Removing assumptions A1 and A2 through grand unification}}\lac{unif}

To make the discussion more robust, we consider the
unification of the gauge group, which is a natural extension
of the SM and accounts for hypercharge quantization. Indeed, if hypercharge is embedded in a simple
gauge group, the coupling of $B$ to two hypercharge gauge
bosons also fixes its coupling to two gluons. Moreover, the
fermions in the same irreducible GUT multiplet must have the
same spacetime chirality.
We allow any number of gauge singlets.

The 2D solution we found by relaxing A1 is no longer possible
if the SM-charged fermions of each generation belong to
a single multiplet and hence have the same chirality.
The simplest example places each generation in a $\rep$ of $\G$,
conventionally called $\SO(10)$ in the GUT literature~\cite{Georgi:1974my,Fritzsch:1974nn}.
We take the minimal fermion content of a non-supersymmetric
$\G$ GUT to be three Weyl multiplets,
\beq
3\times \rep.
\eeq
The argument also applies to some simple supersymmetric extensions.
We return to $\SU(5)$ and $E_6$ in \Sec{determine}. 
The anomaly cancellation (including the global anomaly) in 4D is well-known~\cite{Garcia-Etxebarria:2018ajm}  and we do not perform it. 

\paragraph{Removing A1}
The $\G$ gauge interactions preserve spacetime chirality.
Hence all fermions in each $\rep$ have the same chirality.
We can still choose the chirality of each generation independently.
An anomaly in the SM subgroup would also obstruct gauging $\G$.
For three $\rep$'s of $\G$, the signed multiplicities of the
SM fermions, in the order of \Eq{sm}, are
\beq\laq{net}
 N\times (1,1,1,1,1),\qquad N=\pm1,\pm3,
\eeq
where $N$ is the number of positive-chirality $\rep$'s minus
the number of negative-chirality $\rep$'s.
The hypercharge sum is now
$N C_{D/2+1}$. Since $N \neq 0$, \Eq{four} still selects
4D in the absence of GS fields.

\paragraph{Removing A2}
To see whether GS fields can cancel the anomaly,
we turn on only the gauge fields of
an $\SU(5)$ subgroup of $\G$. Anomaly cancellation in $\G$
must hold for this background as well.
Under this subgroup,
\beq\laq{branch}
 \rep\big|_{\SU(5)}=\mathbf{10}\oplus\ol{\mathbf5}\oplus\mathbf1 \equiv R\oplus\mathbf1.
\eeq

In 6D, we take both the background gauge field and the gauge
transformation along the same $\SU(5)$ generator \(X\).
The box anomaly per generation is proportional to
$\tr_R X^4$, which is $C_4$ in \Eq{Y} with $Q$ replaced by $X$.
Up to normalization, the only quadratic invariant is
$\tr_{\mathbf5}F^2$, with $\tr_{\mathbf5}$ denoting the trace in the
fundamental representation. One factor of $\tr_{\mathbf5}X^2$
comes from the two field strengths in the GS interaction
$B\wedge\tr_{\mathbf5}F^2$ and the other from the transformation
of $B$~\cite{Asaka:2002my}.\footnote{For the
singlet nature of the massless two-forms in the tensor hierarchy
of Becker et al., see Sec.~2.3 of Ref.~\cite{Becker:2016xgv}
and Eq.~(3.22) of Ref.~\cite{Becker:2016rku}.}
After factoring out $N\ne0$, the total gauge variation is
proportional to
\beq
\laq{ano}
 \big[\tr_R X^4-c(\tr_{\mathbf5}X^2)^2\big].
\eeq
The GS couplings fix $c$. Thus the same value of $c$ must
make \Eq{ano} vanish for every choice of $X$.

Let us consider the hypercharge generator and a color generator
in $\SU(5)$. In the fundamental representation, they are
\beq\laq{q}
 Q=\diag(-2,-2,-2,3,3),
\AND
 X_c=\diag(1,-1,0,0,0).
\eeq
Under $X_c$, eight color components of quarks have
charges $\pm1$ and all the other fermions are neutral.
Using $C_4=2280$ (Fig.~\ref{fig:loops}), we find
\beq\laq{comparison}
 c=\begin{cases}
 8/2^2=2 & (X=X_c),\\
 2280/30^2=38/15 & (X=Q).
 \end{cases}
\eeq
Thus we cannot cancel both anomalies and 6D is excluded. 

In 8D, color triplets and antitriplets cancel the
color anomaly, as we can see by taking $X=\diag(1,1,-2,0,0)$.
However, the GS factor $\tr_{\mathbf5}X^2\,\tr_{\mathbf5}X^3$
is nonzero for this $X$, so its coefficient
must vanish, leaving $C_5=4320$ uncanceled.
In 2D, $\tr_R X^2$ cannot factorize since $\tr_{\mathbf5}X=0$.

We next consider even dimensions above eight.

\section{\texorpdfstring{Higher dimensions and large gauge transformations}{Higher dimensions and large gauge transformations}}\lac{other}

In some dimensions $D\geq 10$, the local anomaly factorizes.
Even if GS fields cancel the local anomaly, the path integral
must still be invariant under gauge transformations that cannot
be continuously deformed to the identity, as illustrated by
the Witten anomaly in 4D~\cite{Witten:1982fp}.

We first consider $D=10$ and then apply the same argument
to $D=12,14,16$.

Let us turn on only the $\SU(5)$ gauge fields.
On $S^{10}$, a gauge transformation is a map
$U:S^{10}\to\SU(5)$. The homotopy
classes of these maps form the group
$\pi_{10}(\SU(5))=\Z_{120}$~\cite{Husemoller:1994,Kervaire:1960}.
Let $U_0$ generate this group. Applying $U_0$ 120
times gives a transformation that we can continuously
deform to the identity. Once the local anomaly cancels,
the factor $\mathcal A(U_0)$ by which the path integral
changes under $U_0$ satisfies $\mathcal A(U_0)^{120}=1$.

To calculate $\mathcal A(U_0)$, we embed $\SU(5)$ in
$\SU(6)$~\cite{Elitzur:1984kr}. Since
$\pi_{10}(\SU(6))=0$, we can now deform $U_0$ itself
to the identity. We go from the identity to $U_0^{120}$
one factor at a time in $\SU(6)$ and return to the
identity in $\SU(5)$. The two paths have the same
endpoints and together form a closed path.

Let $\theta$ parametrize this path. Acting on the vacuum,
the gauge transformations give a loop of pure gauge fields.
We fill the loop with a disk by smoothly scaling the gauge
field to zero as $r$ decreases from one to zero.
The phase of the fermion determinant winds $w$ times along
the boundary. For isolated zeros, $w$ is the sum of the
windings around the individual zeros.
The loop of gauge transformations also defines a map
$S^{11}\to\SU(6)$. We use this map to glue the gauge fields
on the two hemispheres of $S^{12}$. The Dirac index on
this sphere equals $w$~\cite{Alvarez-Gaume:1983ict,Lee:2020ewl}.

For one generation we need the phase of the
$\mathbf{10}\oplus\ol{\mathbf5}$ in \Eq{branch}.
To calculate it, we use the antisymmetric representation
of $\SU(6)$, which decomposes under $\SU(5)$ as
\beq
\mathbf{15}\ \to\ \mathbf{10}\oplus\mathbf5.
\eeq
Since $F$ is a two-form, the gauge contribution to
the index on $S^{12}$ is proportional to
$\int_{S^{12}}\tr F^6$. Since the power is even, the
$\mathbf5$ and the $\ol{\mathbf5}$ of the same chirality give the same
contribution. Thus we can use the $\mathbf{15}$ to calculate
the phase of the $\mathbf{10}\oplus\ol{\mathbf5}$.

For a diagonal $\SU(6)$ generator with entries
$x_a$ in the $\mathbf6$, the charges in the $\mathbf{15}$
are $x_a+x_b$ with $a<b$. We have
\[
 \sum_{a<b}(x_a+x_b)^6
 =\frac12\sum_{a,b}(x_a+x_b)^6-2^5\sum_a x_a^6.
\]
The first term on the right gives $6\sum_a x_a^6$
and mixed powers. For instance, $\sum_{a,b}x_a^2x_b^4$
gives $\tr_{\mathbf6}F^2\,\tr_{\mathbf6}F^4$.
The integral of each product of traces vanishes since
each factor is exact on $S^{12}$. The coefficient of
$\tr_{\mathbf6}F^6$ is therefore $6-2^5=-26$~\cite{vanRitbergen:1998pn}.
Thus, 
for three generations we obtain
\beq\laq{su5}
 \mathcal A(U_0)=\exp\!\left(2\pi i\,N k_6\right),\quad
 k_6=-\frac{26}{120}=-\frac{13}{60}.
\eeq
Gauge invariance requires $N$ to be a multiple of
60. Since $N=\pm1,\pm3$ in \Eq{net}, this excludes 10D.

Interestingly, the sign $-1$ under $U_0^{30}$ cannot be detected by considering the SM subgroup alone, as in Ref.~\cite{Borghini:2001sa}.
Indeed, $U_0^{30}$ has order four, whereas $\pi_{10}(G_{\rm SM})=\mathbb Z_{30}\oplus\mathbb Z_{15}$ has no element of order four.

We repeat the calculation in $D=12,14 \AND 16$~\cite{Zhang:1987pw}. The table below shows the subgroup of $\pi_D(\SU(5))$
generated by $U_0$ and the larger group $\SU(j)$ in which
$U_0$ can be continuously deformed to the identity.
It also shows the $\SU(j)$ multiplet that gives the same
phase as one generation of $\SU(5)$ fermions and the
resulting value of $k_j$. We see that the anomaly does
not cancel for any of the values of $N$ allowed for
three generations.

\begingroup
\setlength{\arraycolsep}{3pt}
\[
 \begin{array}{c|c|c|c|c}
 D & \langle U_0\rangle & \SU(j) & \mathrm{multiplet} & k_j \\ \hline
 10 & \Z_{120} & \SU(6) & \mathbf{15} & -13/60 \\
 12 & \Z_{360} & \SU(7) & \mathbf{21}+3\times\ol{\mathbf7} & -1/6 \\
 14 & \Z_{1680} & \SU(8) & \mathbf{28}-2\times\mathbf8 & -61/840 \\
 16 & \Z_{5040} & \SU(9) & \mathbf{36}+5\times\ol{\mathbf9} & -1/20
 \end{array}
\]
\endgroup

Applying the criterion of Ref.~\cite{Saito:2025idl}, we find that
 GS fields cannot cancel these global anomalies.
For $a=30,45,420,630$ in the four
rows, respectively, $U_0^a$ gives a sign $-1$ per generation.
In each case $U_0^{8a}$ can be deformed to the identity,
and the index for eight repetitions is $8ak_j\equiv4\pmod{8}$.
The Adams map~\cite{Adams:1966,Klein:2011} preserves this
unique element of order two in the reduced $K$-theory $\Z_8$
of the mod-8 Moore space, so the sign persists in $D+8$.
Thus we exclude all even $D\geq10$.

As a consequence, only 4D is allowed for three $\rep$'s of
$\Spin(10)$. 

\section{\texorpdfstring{Comparison with $\SU(5)$ and $E_6$}{Comparison with SU(5) and E6}}\lac{determine}

In $\SU(5)$~\cite{Georgi:1974sy}, we
can choose the chiralities of the $\mathbf{10}$ and
$\ol{\mathbf5}$ independently. For instance, in 2D we take
\[
 2\times\mathbf{10}_+ \oplus \mathbf{10}_- \oplus 3\times\ol{\mathbf5}_- \oplus 5\times\mathbf{1}_+ .
\]
Here $\pm$ denotes the spacetime chirality. The quadratic index of the
$\mathbf{10}$ is three times that of the $\ol{\mathbf5}$. The
gauge and gravitational anomaly coefficients are
\[
 \begin{aligned}
  3(2-1)-3 &=0,\\
  10(2-1)-3\times5+5 &=0,
 \end{aligned}
\]
respectively. On $S^2$ there is no large gauge
transformation since $\pi_2(\SU(5))=0$.

Thus $\SU(5)$ admits both 2D and 4D. In $\G$, the
$\mathbf{10}$ and $\ol{\mathbf5}$ in each $\rep$ have the same
chirality. This excludes the 2D assignment.

In $E_6$, the fermions of each generation also have
the same chirality. However, under $\G$ we have
$\mathbf{27}=\rep\oplus\mathbf{10}\oplus\mathbf1$~\cite{Slansky:1981yr}.
The extra $\mathbf{10}$ contributes $1$ and $7/15$
to the two values of $c$ in \Eq{comparison}, respectively.
Both generators therefore give $c=3$. Indeed, the irreducible gauge anomaly
vanishes, and a GS field and gauge singlets allow anomaly
cancellation in 6D~\cite{Borghini:2001sa}.

Thus, among these three fermion assignments, only
three $\rep$'s of $\G$ select 4D.

Requiring anomaly cancellation to single out 4D can therefore
constrain the fundamental gauge group.

\section{Conclusions and discussion}

We have shown that the observed hypercharges of the quarks and
leptons single out 4D through anomaly cancellation if all the
fermions in each generation have the same chirality
and we do not introduce Green--Schwarz fields.
Grand unification provides a natural explanation for this
common chirality.

In $\SU(5)$, the $\mathbf{10}$ and $\ol{\mathbf5}$ can have
different chiralities, allowing anomaly cancellation in 2D.
In $E_6$, although each generation forms a single $\mathbf{27}$,
the additional fermions allow anomaly cancellation in 6D
with the Green--Schwarz mechanism.
Interestingly, in $\SO(10)$, local and global gauge anomalies
together single out 4D for three generations of $\mathbf{16}$'s,
irrespective of the chirality of each generation and even in
the presence of Green--Schwarz fields. This conclusion also holds in supersymmetric extensions
if the additional fermions give no net contribution to the
gauge anomalies in each dimension. 

Our results suggest that the observed dimensionality of
spacetime may provide a clue to the underlying gauge symmetry
of Nature.

Here 4D refers to the spacetime in which the quarks and
leptons propagate. Our argument does not exclude extra
dimensions in which only gauge singlets propagate. In fact,
even the $\SO(10)$ gauge multiplet, including the gaugino,
can propagate in a fifth dimension while the quarks and
leptons are confined to 4D.

In Higgs-anomaly mediation~\cite{Yin:2016shg} (see also \cite{Yamaguchi:2016oqz, Yanagida:2018eho,Yanagida:2020jzy}), the gauge and
Higgs multiplets can propagate in the bulk, with only the
Higgs multiplets coupled directly to the SUSY-breaking sector
at tree level. The quarks and leptons are separated from this
sector along the extra dimension~\cite{Yanagida:2020jzy}.
Squarks and sleptons acquire soft masses through Higgs loops
and anomaly mediation. Interestingly, a large threshold correction to the
bottom and tau Yukawa coupling can make $y_t$, $y_b$ and $y_\tau$
nearly equal at the scale where the gauge couplings
unify~\cite{Yin:2016shg}, as expected in simple supersymmetric
$\SO(10)$ models. This model is consistent with the 4D selection because the quarks and leptons are confined to a four-dimensional brane.

\begin{acknowledgments}
\emph{Acknowledgments.}---This work was supported by JSPS KAKENHI
(Grant Nos.~22K14029, 23K22486, and 26K00695) and by the
Selective Research Fund and the Incentive Research Fund of
Tokyo Metropolitan University. The author used ChatGPT
(OpenAI) to learn the relevant mathematics. The idea and
the arguments presented here are the author's.
\end{acknowledgments}


\renewcommand{\bibfont}{\footnotesize\linespread{0.98}\selectfont}
\bibliography{ref}

\begin{thebibliography}{34}%
\makeatletter
\providecommand \@ifxundefined [1]{%
 \@ifx{#1\undefined}
}%
\providecommand \@ifnum [1]{%
 \ifnum #1\expandafter \@firstoftwo
 \else \expandafter \@secondoftwo
 \fi
}%
\providecommand \@ifx [1]{%
 \ifx #1\expandafter \@firstoftwo
 \else \expandafter \@secondoftwo
 \fi
}%
\providecommand \natexlab [1]{#1}%
\providecommand \enquote  [1]{``#1''}%
\providecommand \bibnamefont  [1]{#1}%
\providecommand \bibfnamefont [1]{#1}%
\providecommand \citenamefont [1]{#1}%
\providecommand \href@noop [0]{\@secondoftwo}%
\providecommand \href [0]{\begingroup \@sanitize@url \@href}%
\providecommand \@href[1]{\@@startlink{#1}\@@href}%
\providecommand \@@href[1]{\endgroup#1\@@endlink}%
\providecommand \@sanitize@url [0]{\catcode `\\12\catcode `\$12\catcode
  `\&12\catcode `\#12\catcode `\^12\catcode `\_12\catcode `\%12\relax}%
\providecommand \@@startlink[1]{}%
\providecommand \@@endlink[0]{}%
\providecommand \url  [0]{\begingroup\@sanitize@url \@url }%
\providecommand \@url [1]{\endgroup\@href {#1}{\urlprefix }}%
\providecommand \urlprefix  [0]{URL }%
\providecommand \Eprint [0]{\href }%
\providecommand \doibase [0]{https://doi.org/}%
\providecommand \selectlanguage [0]{\@gobble}%
\providecommand \bibinfo  [0]{\@secondoftwo}%
\providecommand \bibfield  [0]{\@secondoftwo}%
\providecommand \translation [1]{[#1]}%
\providecommand \BibitemOpen [0]{}%
\providecommand \bibitemStop [0]{}%
\providecommand \bibitemNoStop [0]{.\EOS\space}%
\providecommand \EOS [0]{\spacefactor3000\relax}%
\providecommand \BibitemShut  [1]{\csname bibitem#1\endcsname}%
\let\auto@bib@innerbib\@empty
\bibitem [{\citenamefont {Polchinski}(2007)}]{Polchinski:1998rr}%
  \BibitemOpen
  \bibfield  {author} {\bibinfo {author} {\bibfnamefont {J.}~\bibnamefont
  {Polchinski}},\ }\href {https://doi.org/10.1017/CBO9780511618123} {\emph
  {\bibinfo {title} {{String theory. Vol. 2: Superstring theory and
  beyond}}}},\ Cambridge Monographs on Mathematical Physics\ (\bibinfo
  {publisher} {Cambridge University Press},\ \bibinfo {year}
  {2007})\BibitemShut {NoStop}%
\bibitem [{\citenamefont {Green}\ and\ \citenamefont
  {Schwarz}(1984)}]{Green:1984sg}%
  \BibitemOpen
  \bibfield  {author} {\bibinfo {author} {\bibfnamefont {M.~B.}\ \bibnamefont
  {Green}}\ and\ \bibinfo {author} {\bibfnamefont {J.~H.}\ \bibnamefont
  {Schwarz}},\ }\bibfield  {title} {\bibinfo {title} {{Anomaly Cancellation in
  Supersymmetric D=10 Gauge Theory and Superstring Theory}},\ }\href
  {https://doi.org/10.1016/0370-2693(84)91565-X} {\bibfield  {journal}
  {\bibinfo  {journal} {Phys. Lett. B}\ }\textbf {\bibinfo {volume} {149}},\
  \bibinfo {pages} {117} (\bibinfo {year} {1984})}\BibitemShut {NoStop}%
\bibitem [{\citenamefont {Alvarez-Gaume}\ and\ \citenamefont
  {Vazquez-Mozo}(2024)}]{Alvarez-Gaume:2022aak}%
  \BibitemOpen
  \bibfield  {author} {\bibinfo {author} {\bibfnamefont {L.}~\bibnamefont
  {Alvarez-Gaume}}\ and\ \bibinfo {author} {\bibfnamefont {M.~A.}\ \bibnamefont
  {Vazquez-Mozo}},\ }\bibinfo {title} {{Anomalies and the Green-Schwarz
  Mechanism}}\ (\bibinfo {year} {2024})\ \Eprint
  {https://arxiv.org/abs/2211.06467} {arXiv:2211.06467 [hep-th]} \BibitemShut
  {NoStop}%
\bibitem [{\citenamefont {Borghini}\ \emph {et~al.}(2002)\citenamefont
  {Borghini}, \citenamefont {Gouverneur},\ and\ \citenamefont
  {Tytgat}}]{Borghini:2001sa}%
  \BibitemOpen
  \bibfield  {author} {\bibinfo {author} {\bibfnamefont {N.}~\bibnamefont
  {Borghini}}, \bibinfo {author} {\bibfnamefont {Y.}~\bibnamefont
  {Gouverneur}},\ and\ \bibinfo {author} {\bibfnamefont {M.~H.~G.}\
  \bibnamefont {Tytgat}},\ }\bibfield  {title} {\bibinfo {title} {{Anomalies
  and fermion content of grand unified theories in extra dimensions}},\ }\href
  {https://doi.org/10.1103/PhysRevD.65.025017} {\bibfield  {journal} {\bibinfo
  {journal} {Phys. Rev. D}\ }\textbf {\bibinfo {volume} {65}},\ \bibinfo
  {pages} {025017} (\bibinfo {year} {2002})},\ \Eprint
  {https://arxiv.org/abs/hep-ph/0108094} {arXiv:hep-ph/0108094} \BibitemShut
  {NoStop}%
\bibitem [{\citenamefont {Georgi}\ and\ \citenamefont
  {Glashow}(1974)}]{Georgi:1974sy}%
  \BibitemOpen
  \bibfield  {author} {\bibinfo {author} {\bibfnamefont {H.}~\bibnamefont
  {Georgi}}\ and\ \bibinfo {author} {\bibfnamefont {S.~L.}\ \bibnamefont
  {Glashow}},\ }\bibfield  {title} {\bibinfo {title} {{Unity of All Elementary
  Particle Forces}},\ }\href {https://doi.org/10.1103/PhysRevLett.32.438}
  {\bibfield  {journal} {\bibinfo  {journal} {Phys. Rev. Lett.}\ }\textbf
  {\bibinfo {volume} {32}},\ \bibinfo {pages} {438} (\bibinfo {year}
  {1974})}\BibitemShut {NoStop}%
\bibitem [{\citenamefont {Brandenberger}\ and\ \citenamefont
  {Vafa}(1989)}]{Brandenberger:1988aj}%
  \BibitemOpen
  \bibfield  {author} {\bibinfo {author} {\bibfnamefont {R.~H.}\ \bibnamefont
  {Brandenberger}}\ and\ \bibinfo {author} {\bibfnamefont {C.}~\bibnamefont
  {Vafa}},\ }\bibfield  {title} {\bibinfo {title} {{Superstrings in the Early
  Universe}},\ }\href {https://doi.org/10.1016/0550-3213(89)90037-0} {\bibfield
   {journal} {\bibinfo  {journal} {Nucl. Phys. B}\ }\textbf {\bibinfo {volume}
  {316}},\ \bibinfo {pages} {391} (\bibinfo {year} {1989})}\BibitemShut
  {NoStop}%
\bibitem [{\citenamefont {Yin}(2026)}]{Yin:2026cte}%
  \BibitemOpen
  \bibfield  {author} {\bibinfo {author} {\bibfnamefont {W.}~\bibnamefont
  {Yin}},\ }\bibfield  {title} {\bibinfo {title} {{Why 4D? Spontaneous
  Dimensional Selection from Gauge Criticality}},\ }\href@noop {} {\  (\bibinfo
  {year} {2026})},\ \Eprint {https://arxiv.org/abs/2607.28615}
  {arXiv:2607.28615 [hep-ph]} \BibitemShut {NoStop}%
\bibitem [{\citenamefont {Geng}\ and\ \citenamefont
  {Marshak}(1989)}]{Geng:1989tcu}%
  \BibitemOpen
  \bibfield  {author} {\bibinfo {author} {\bibfnamefont {C.~Q.}\ \bibnamefont
  {Geng}}\ and\ \bibinfo {author} {\bibfnamefont {R.~E.}\ \bibnamefont
  {Marshak}},\ }\bibfield  {title} {\bibinfo {title} {{Uniqueness of Quark and
  Lepton Representations in the Standard Model From the Anomalies Viewpoint}},\
  }\href {https://doi.org/10.1103/PhysRevD.39.693} {\bibfield  {journal}
  {\bibinfo  {journal} {Phys. Rev. D}\ }\textbf {\bibinfo {volume} {39}},\
  \bibinfo {pages} {693} (\bibinfo {year} {1989})}\BibitemShut {NoStop}%
\bibitem [{\citenamefont {Minahan}\ \emph {et~al.}(1990)\citenamefont
  {Minahan}, \citenamefont {Ramond},\ and\ \citenamefont
  {Warner}}]{Minahan:1989vd}%
  \BibitemOpen
  \bibfield  {author} {\bibinfo {author} {\bibfnamefont {J.~A.}\ \bibnamefont
  {Minahan}}, \bibinfo {author} {\bibfnamefont {P.}~\bibnamefont {Ramond}},\
  and\ \bibinfo {author} {\bibfnamefont {R.~C.}\ \bibnamefont {Warner}},\
  }\bibfield  {title} {\bibinfo {title} {{A Comment on Anomaly Cancellation in
  the Standard Model}},\ }\href {https://doi.org/10.1103/PhysRevD.41.715}
  {\bibfield  {journal} {\bibinfo  {journal} {Phys. Rev. D}\ }\textbf {\bibinfo
  {volume} {41}},\ \bibinfo {pages} {715} (\bibinfo {year} {1990})}\BibitemShut
  {NoStop}%
\bibitem [{\citenamefont {Yin}(2018)}]{Yin:2018qcs}%
  \BibitemOpen
  \bibfield  {author} {\bibinfo {author} {\bibfnamefont {W.}~\bibnamefont
  {Yin}},\ }\bibfield  {title} {\bibinfo {title} {{Charge Quantization and
  Neutrino Mass from Planck-scale SUSY}},\ }\href
  {https://doi.org/10.1016/j.physletb.2018.09.023} {\bibfield  {journal}
  {\bibinfo  {journal} {Phys. Lett. B}\ }\textbf {\bibinfo {volume} {785}},\
  \bibinfo {pages} {585} (\bibinfo {year} {2018})},\ \Eprint
  {https://arxiv.org/abs/1808.00440} {arXiv:1808.00440 [hep-ph]} \BibitemShut
  {NoStop}%
\bibitem [{\citenamefont {Dobrescu}\ and\ \citenamefont
  {Poppitz}(2001)}]{Dobrescu:2001ae}%
  \BibitemOpen
  \bibfield  {author} {\bibinfo {author} {\bibfnamefont {B.~A.}\ \bibnamefont
  {Dobrescu}}\ and\ \bibinfo {author} {\bibfnamefont {E.}~\bibnamefont
  {Poppitz}},\ }\bibfield  {title} {\bibinfo {title} {{Number of fermion
  generations derived from anomaly cancellation}},\ }\href
  {https://doi.org/10.1103/PhysRevLett.87.031801} {\bibfield  {journal}
  {\bibinfo  {journal} {Phys. Rev. Lett.}\ }\textbf {\bibinfo {volume} {87}},\
  \bibinfo {pages} {031801} (\bibinfo {year} {2001})},\ \Eprint
  {https://arxiv.org/abs/hep-ph/0102010} {arXiv:hep-ph/0102010} \BibitemShut
  {NoStop}%
\bibitem [{\citenamefont {Okubo}\ \emph {et~al.}(1988)\citenamefont {Okubo},
  \citenamefont {Zhang}, \citenamefont {Tosa},\ and\ \citenamefont
  {Marshak}}]{Okubo:1987dj}%
  \BibitemOpen
  \bibfield  {author} {\bibinfo {author} {\bibfnamefont {S.}~\bibnamefont
  {Okubo}}, \bibinfo {author} {\bibfnamefont {H.}~\bibnamefont {Zhang}},
  \bibinfo {author} {\bibfnamefont {Y.}~\bibnamefont {Tosa}},\ and\ \bibinfo
  {author} {\bibfnamefont {R.~E.}\ \bibnamefont {Marshak}},\ }\bibfield
  {title} {\bibinfo {title} {{SU($N$) Global Gauge Anomalies in Even
  Dimensions}},\ }\href {https://doi.org/10.1103/PhysRevD.37.1655} {\bibfield
  {journal} {\bibinfo  {journal} {Phys. Rev. D}\ }\textbf {\bibinfo {volume}
  {37}},\ \bibinfo {pages} {1655} (\bibinfo {year} {1988})}\BibitemShut
  {NoStop}%
\bibitem [{\citenamefont {Frampton}\ and\ \citenamefont
  {Kephart}(1983)}]{Frampton:1983nr}%
  \BibitemOpen
  \bibfield  {author} {\bibinfo {author} {\bibfnamefont {P.~H.}\ \bibnamefont
  {Frampton}}\ and\ \bibinfo {author} {\bibfnamefont {T.~W.}\ \bibnamefont
  {Kephart}},\ }\bibfield  {title} {\bibinfo {title} {{The Analysis of
  Anomalies in Higher Space-time Dimensions}},\ }\href
  {https://doi.org/10.1103/PhysRevD.28.1010} {\bibfield  {journal} {\bibinfo
  {journal} {Phys. Rev. D}\ }\textbf {\bibinfo {volume} {28}},\ \bibinfo
  {pages} {1010} (\bibinfo {year} {1983})}\BibitemShut {NoStop}%
\bibitem [{\citenamefont {Georgi}(1975)}]{Georgi:1974my}%
  \BibitemOpen
  \bibfield  {author} {\bibinfo {author} {\bibfnamefont {H.}~\bibnamefont
  {Georgi}},\ }\bibfield  {title} {\bibinfo {title} {{The State of the
  Art{\textemdash}Gauge Theories}},\ }\href {https://doi.org/10.1063/1.2947450}
  {\bibfield  {journal} {\bibinfo  {journal} {AIP Conf. Proc.}\ }\textbf
  {\bibinfo {volume} {23}},\ \bibinfo {pages} {575} (\bibinfo {year}
  {1975})}\BibitemShut {NoStop}%
\bibitem [{\citenamefont {Fritzsch}\ and\ \citenamefont
  {Minkowski}(1975)}]{Fritzsch:1974nn}%
  \BibitemOpen
  \bibfield  {author} {\bibinfo {author} {\bibfnamefont {H.}~\bibnamefont
  {Fritzsch}}\ and\ \bibinfo {author} {\bibfnamefont {P.}~\bibnamefont
  {Minkowski}},\ }\bibfield  {title} {\bibinfo {title} {{Unified Interactions
  of Leptons and Hadrons}},\ }\href
  {https://doi.org/10.1016/0003-4916(75)90211-0} {\bibfield  {journal}
  {\bibinfo  {journal} {Annals Phys.}\ }\textbf {\bibinfo {volume} {93}},\
  \bibinfo {pages} {193} (\bibinfo {year} {1975})}\BibitemShut {NoStop}%
\bibitem [{\citenamefont {Garc{\'\i}a-Etxebarria}\ and\ \citenamefont
  {Montero}(2019)}]{Garcia-Etxebarria:2018ajm}%
  \BibitemOpen
  \bibfield  {author} {\bibinfo {author} {\bibfnamefont {I.}~\bibnamefont
  {Garc{\'\i}a-Etxebarria}}\ and\ \bibinfo {author} {\bibfnamefont
  {M.}~\bibnamefont {Montero}},\ }\bibfield  {title} {\bibinfo {title}
  {{Dai-Freed anomalies in particle physics}},\ }\href
  {https://doi.org/10.1007/JHEP08(2019)003} {\bibfield  {journal} {\bibinfo
  {journal} {JHEP}\ }\textbf {\bibinfo {volume} {08}},\ \bibinfo {pages}
  {003}},\ \Eprint {https://arxiv.org/abs/1808.00009} {arXiv:1808.00009
  [hep-th]} \BibitemShut {NoStop}%
\bibitem [{\citenamefont {Asaka}\ \emph {et~al.}(2003)\citenamefont {Asaka},
  \citenamefont {Buchmuller},\ and\ \citenamefont {Covi}}]{Asaka:2002my}%
  \BibitemOpen
  \bibfield  {author} {\bibinfo {author} {\bibfnamefont {T.}~\bibnamefont
  {Asaka}}, \bibinfo {author} {\bibfnamefont {W.}~\bibnamefont {Buchmuller}},\
  and\ \bibinfo {author} {\bibfnamefont {L.}~\bibnamefont {Covi}},\ }\bibfield
  {title} {\bibinfo {title} {{Bulk and brane anomalies in six-dimensions}},\
  }\href {https://doi.org/10.1016/S0550-3213(02)00976-8} {\bibfield  {journal}
  {\bibinfo  {journal} {Nucl. Phys. B}\ }\textbf {\bibinfo {volume} {648}},\
  \bibinfo {pages} {231} (\bibinfo {year} {2003})},\ \Eprint
  {https://arxiv.org/abs/hep-ph/0209144} {arXiv:hep-ph/0209144} \BibitemShut
  {NoStop}%
\bibitem [{\citenamefont {Becker}\ \emph
  {et~al.}(2016{\natexlab{a}})\citenamefont {Becker}, \citenamefont {Becker},
  \citenamefont {Linch},\ and\ \citenamefont {Robbins}}]{Becker:2016xgv}%
  \BibitemOpen
  \bibfield  {author} {\bibinfo {author} {\bibfnamefont {K.}~\bibnamefont
  {Becker}}, \bibinfo {author} {\bibfnamefont {M.}~\bibnamefont {Becker}},
  \bibinfo {author} {\bibfnamefont {W.~D.}\ \bibnamefont {Linch}},\ and\
  \bibinfo {author} {\bibfnamefont {D.}~\bibnamefont {Robbins}},\ }\bibfield
  {title} {\bibinfo {title} {{Abelian tensor hierarchy in 4D, N = 1
  superspace}},\ }\href {https://doi.org/10.1007/JHEP03(2016)052} {\bibfield
  {journal} {\bibinfo  {journal} {JHEP}\ }\textbf {\bibinfo {volume} {03}},\
  \bibinfo {pages} {052}},\ \Eprint {https://arxiv.org/abs/1601.03066}
  {arXiv:1601.03066 [hep-th]} \BibitemShut {NoStop}%
\bibitem [{\citenamefont {Becker}\ \emph
  {et~al.}(2016{\natexlab{b}})\citenamefont {Becker}, \citenamefont {Becker},
  \citenamefont {Linch},\ and\ \citenamefont {Robbins}}]{Becker:2016rku}%
  \BibitemOpen
  \bibfield  {author} {\bibinfo {author} {\bibfnamefont {K.}~\bibnamefont
  {Becker}}, \bibinfo {author} {\bibfnamefont {M.}~\bibnamefont {Becker}},
  \bibinfo {author} {\bibfnamefont {W.~D.}\ \bibnamefont {Linch}},\ and\
  \bibinfo {author} {\bibfnamefont {D.}~\bibnamefont {Robbins}},\ }\bibfield
  {title} {\bibinfo {title} {{Chern-Simons actions and their gaugings in 4D, $N
  =$ 1 superspace}},\ }\href {https://doi.org/10.1007/JHEP06(2016)097}
  {\bibfield  {journal} {\bibinfo  {journal} {JHEP}\ }\textbf {\bibinfo
  {volume} {06}},\ \bibinfo {pages} {097}},\ \Eprint
  {https://arxiv.org/abs/1603.07362} {arXiv:1603.07362 [hep-th]} \BibitemShut
  {NoStop}%
\bibitem [{\citenamefont {Witten}(1982)}]{Witten:1982fp}%
  \BibitemOpen
  \bibfield  {author} {\bibinfo {author} {\bibfnamefont {E.}~\bibnamefont
  {Witten}},\ }\bibfield  {title} {\bibinfo {title} {{An SU(2) Anomaly}},\
  }\href {https://doi.org/10.1016/0370-2693(82)90728-6} {\bibfield  {journal}
  {\bibinfo  {journal} {Phys. Lett. B}\ }\textbf {\bibinfo {volume} {117}},\
  \bibinfo {pages} {324} (\bibinfo {year} {1982})}\BibitemShut {NoStop}%
\bibitem [{\citenamefont {Husemoller}(1994)}]{Husemoller:1994}%
  \BibitemOpen
  \bibfield  {author} {\bibinfo {author} {\bibfnamefont {D.}~\bibnamefont
  {Husemoller}},\ }\href {https://doi.org/10.1007/978-1-4757-2261-1} {\emph
  {\bibinfo {title} {{Fibre Bundles}}}},\ \bibinfo {edition} {3rd}\ ed.,\
  \bibinfo {series} {Graduate Texts in Mathematics}, Vol.~\bibinfo {volume}
  {20}\ (\bibinfo  {publisher} {Springer New York},\ \bibinfo {year}
  {1994})\BibitemShut {NoStop}%
\bibitem [{\citenamefont {Kervaire}(1960)}]{Kervaire:1960}%
  \BibitemOpen
  \bibfield  {author} {\bibinfo {author} {\bibfnamefont {M.~A.}\ \bibnamefont
  {Kervaire}},\ }\bibfield  {title} {\bibinfo {title} {Some nonstable homotopy
  groups of {Lie} groups},\ }\href {https://doi.org/10.1215/ijm/1255455861}
  {\bibfield  {journal} {\bibinfo  {journal} {Illinois Journal of Mathematics}\
  }\textbf {\bibinfo {volume} {4}},\ \bibinfo {pages} {161} (\bibinfo {year}
  {1960})}\BibitemShut {NoStop}%
\bibitem [{\citenamefont {Elitzur}\ and\ \citenamefont
  {Nair}(1984)}]{Elitzur:1984kr}%
  \BibitemOpen
  \bibfield  {author} {\bibinfo {author} {\bibfnamefont {S.}~\bibnamefont
  {Elitzur}}\ and\ \bibinfo {author} {\bibfnamefont {V.~P.}\ \bibnamefont
  {Nair}},\ }\bibfield  {title} {\bibinfo {title} {{Nonperturbative Anomalies
  in Higher Dimensions}},\ }\href
  {https://doi.org/10.1016/0550-3213(84)90024-5} {\bibfield  {journal}
  {\bibinfo  {journal} {Nucl. Phys. B}\ }\textbf {\bibinfo {volume} {243}},\
  \bibinfo {pages} {205} (\bibinfo {year} {1984})}\BibitemShut {NoStop}%
\bibitem [{\citenamefont {Alvarez-Gaume}\ and\ \citenamefont
  {Ginsparg}(1984)}]{Alvarez-Gaume:1983ict}%
  \BibitemOpen
  \bibfield  {author} {\bibinfo {author} {\bibfnamefont {L.}~\bibnamefont
  {Alvarez-Gaume}}\ and\ \bibinfo {author} {\bibfnamefont {P.~H.}\ \bibnamefont
  {Ginsparg}},\ }\bibfield  {title} {\bibinfo {title} {{The Topological Meaning
  of Nonabelian Anomalies}},\ }\href
  {https://doi.org/10.1016/0550-3213(84)90487-5} {\bibfield  {journal}
  {\bibinfo  {journal} {Nucl. Phys. B}\ }\textbf {\bibinfo {volume} {243}},\
  \bibinfo {pages} {449} (\bibinfo {year} {1984})}\BibitemShut {NoStop}%
\bibitem [{\citenamefont {Lee}\ and\ \citenamefont
  {Tachikawa}(2021)}]{Lee:2020ewl}%
  \BibitemOpen
  \bibfield  {author} {\bibinfo {author} {\bibfnamefont {Y.}~\bibnamefont
  {Lee}}\ and\ \bibinfo {author} {\bibfnamefont {Y.}~\bibnamefont
  {Tachikawa}},\ }\bibfield  {title} {\bibinfo {title} {{Some comments on 6D
  global gauge anomalies}},\ }\href {https://doi.org/10.1093/ptep/ptab015}
  {\bibfield  {journal} {\bibinfo  {journal} {PTEP}\ }\textbf {\bibinfo
  {volume} {2021}},\ \bibinfo {pages} {08B103} (\bibinfo {year} {2021})},\
  \Eprint {https://arxiv.org/abs/2012.11622} {arXiv:2012.11622 [hep-th]}
  \BibitemShut {NoStop}%
\bibitem [{\citenamefont {van Ritbergen}\ \emph {et~al.}(1999)\citenamefont
  {van Ritbergen}, \citenamefont {Schellekens},\ and\ \citenamefont
  {Vermaseren}}]{vanRitbergen:1998pn}%
  \BibitemOpen
  \bibfield  {author} {\bibinfo {author} {\bibfnamefont {T.}~\bibnamefont {van
  Ritbergen}}, \bibinfo {author} {\bibfnamefont {A.~N.}\ \bibnamefont
  {Schellekens}},\ and\ \bibinfo {author} {\bibfnamefont {J.~A.~M.}\
  \bibnamefont {Vermaseren}},\ }\bibfield  {title} {\bibinfo {title} {{Group
  theory factors for Feynman diagrams}},\ }\href
  {https://doi.org/10.1142/S0217751X99000038} {\bibfield  {journal} {\bibinfo
  {journal} {Int. J. Mod. Phys. A}\ }\textbf {\bibinfo {volume} {14}},\
  \bibinfo {pages} {41} (\bibinfo {year} {1999})},\ \Eprint
  {https://arxiv.org/abs/hep-ph/9802376} {arXiv:hep-ph/9802376} \BibitemShut
  {NoStop}%
\bibitem [{\citenamefont {Zhang}\ \emph {et~al.}(1988)\citenamefont {Zhang},
  \citenamefont {Okubo},\ and\ \citenamefont {Tosa}}]{Zhang:1987pw}%
  \BibitemOpen
  \bibfield  {author} {\bibinfo {author} {\bibfnamefont {H.-z.}\ \bibnamefont
  {Zhang}}, \bibinfo {author} {\bibfnamefont {S.}~\bibnamefont {Okubo}},\ and\
  \bibinfo {author} {\bibfnamefont {Y.}~\bibnamefont {Tosa}},\ }\bibfield
  {title} {\bibinfo {title} {{Global Gauge Anomalies for Simple Lie
  Algebras}},\ }\href {https://doi.org/10.1103/PhysRevD.37.2946} {\bibfield
  {journal} {\bibinfo  {journal} {Phys. Rev. D}\ }\textbf {\bibinfo {volume}
  {37}},\ \bibinfo {pages} {2946} (\bibinfo {year} {1988})}\BibitemShut
  {NoStop}%
\bibitem [{\citenamefont {Saito}\ and\ \citenamefont
  {Tachikawa}(2025)}]{Saito:2025idl}%
  \BibitemOpen
  \bibfield  {author} {\bibinfo {author} {\bibfnamefont {S.}~\bibnamefont
  {Saito}}\ and\ \bibinfo {author} {\bibfnamefont {Y.}~\bibnamefont
  {Tachikawa}},\ }\bibfield  {title} {\bibinfo {title} {{Cancelling mod-2
  anomalies by Green-Schwarz mechanism with $B_{\mu\nu}$}},\ }\href
  {https://doi.org/10.21468/SciPostPhys.19.1.017} {\bibfield  {journal}
  {\bibinfo  {journal} {SciPost Phys.}\ }\textbf {\bibinfo {volume} {19}},\
  \bibinfo {pages} {017} (\bibinfo {year} {2025})},\ \Eprint
  {https://arxiv.org/abs/2411.09223} {arXiv:2411.09223 [hep-th]} \BibitemShut
  {NoStop}%
\bibitem [{\citenamefont {Adams}(1966)}]{Adams:1966}%
  \BibitemOpen
  \bibfield  {author} {\bibinfo {author} {\bibfnamefont {J.~F.}\ \bibnamefont
  {Adams}},\ }\bibfield  {title} {\bibinfo {title} {On the groups
  {$J(X)$}---{IV}},\ }\href {https://doi.org/10.1016/0040-9383(66)90004-8}
  {\bibfield  {journal} {\bibinfo  {journal} {Topology}\ }\textbf {\bibinfo
  {volume} {5}},\ \bibinfo {pages} {21} (\bibinfo {year} {1966})}\BibitemShut
  {NoStop}%
\bibitem [{\citenamefont {Slansky}(1981)}]{Slansky:1981yr}%
  \BibitemOpen
  \bibfield  {author} {\bibinfo {author} {\bibfnamefont {R.}~\bibnamefont
  {Slansky}},\ }\bibfield  {title} {\bibinfo {title} {{Group Theory for Unified
  Model Building}},\ }\href {https://doi.org/10.1016/0370-1573(81)90092-2}
  {\bibfield  {journal} {\bibinfo  {journal} {Phys. Rept.}\ }\textbf {\bibinfo
  {volume} {79}},\ \bibinfo {pages} {1} (\bibinfo {year} {1981})}\BibitemShut
  {NoStop}%
\bibitem [{\citenamefont {Yin}\ and\ \citenamefont
  {Yokozaki}(2016)}]{Yin:2016shg}%
  \BibitemOpen
  \bibfield  {author} {\bibinfo {author} {\bibfnamefont {W.}~\bibnamefont
  {Yin}}\ and\ \bibinfo {author} {\bibfnamefont {N.}~\bibnamefont {Yokozaki}},\
  }\bibfield  {title} {\bibinfo {title} {{Splitting mass spectra and muon g
  {\ensuremath{-}} 2 in Higgs-anomaly mediation}},\ }\href
  {https://doi.org/10.1016/j.physletb.2016.09.024} {\bibfield  {journal}
  {\bibinfo  {journal} {Phys. Lett. B}\ }\textbf {\bibinfo {volume} {762}},\
  \bibinfo {pages} {72} (\bibinfo {year} {2016})},\ \Eprint
  {https://arxiv.org/abs/1607.05705} {arXiv:1607.05705 [hep-ph]} \BibitemShut
  {NoStop}%
\bibitem [{\citenamefont {Yamaguchi}\ and\ \citenamefont
  {Yin}(2018)}]{Yamaguchi:2016oqz}%
  \BibitemOpen
  \bibfield  {author} {\bibinfo {author} {\bibfnamefont {M.}~\bibnamefont
  {Yamaguchi}}\ and\ \bibinfo {author} {\bibfnamefont {W.}~\bibnamefont
  {Yin}},\ }\bibfield  {title} {\bibinfo {title} {{A novel approach to finely
  tuned supersymmetric standard models: The case of the non-universal Higgs
  mass model}},\ }\href {https://doi.org/10.1093/ptep/pty002} {\bibfield
  {journal} {\bibinfo  {journal} {PTEP}\ }\textbf {\bibinfo {volume} {2018}},\
  \bibinfo {pages} {023B06} (\bibinfo {year} {2018})},\ \Eprint
  {https://arxiv.org/abs/1606.04953} {arXiv:1606.04953 [hep-ph]} \BibitemShut
  {NoStop}%
\bibitem [{\citenamefont {Yanagida}\ \emph {et~al.}(2018)\citenamefont
  {Yanagida}, \citenamefont {Yin},\ and\ \citenamefont
  {Yokozaki}}]{Yanagida:2018eho}%
  \BibitemOpen
  \bibfield  {author} {\bibinfo {author} {\bibfnamefont {T.~T.}\ \bibnamefont
  {Yanagida}}, \bibinfo {author} {\bibfnamefont {W.}~\bibnamefont {Yin}},\ and\
  \bibinfo {author} {\bibfnamefont {N.}~\bibnamefont {Yokozaki}},\ }\bibfield
  {title} {\bibinfo {title} {{Flavor-Safe Light Squarks in Higgs-Anomaly
  Mediation}},\ }\href {https://doi.org/10.1007/JHEP04(2018)012} {\bibfield
  {journal} {\bibinfo  {journal} {JHEP}\ }\textbf {\bibinfo {volume} {04}},\
  \bibinfo {pages} {012}},\ \Eprint {https://arxiv.org/abs/1801.05785}
  {arXiv:1801.05785 [hep-ph]} \BibitemShut {NoStop}%
\bibitem [{\citenamefont {Yanagida}\ \emph {et~al.}(2020)\citenamefont
  {Yanagida}, \citenamefont {Yin},\ and\ \citenamefont
  {Yokozaki}}]{Yanagida:2020jzy}%
  \BibitemOpen
  \bibfield  {author} {\bibinfo {author} {\bibfnamefont {T.~T.}\ \bibnamefont
  {Yanagida}}, \bibinfo {author} {\bibfnamefont {W.}~\bibnamefont {Yin}},\ and\
  \bibinfo {author} {\bibfnamefont {N.}~\bibnamefont {Yokozaki}},\ }\bibfield
  {title} {\bibinfo {title} {{Muon $g-2$ in Higgs-anomaly mediation}},\ }\href
  {https://doi.org/10.1007/JHEP06(2020)154} {\bibfield  {journal} {\bibinfo
  {journal} {JHEP}\ }\textbf {\bibinfo {volume} {06}},\ \bibinfo {pages}
  {154}},\ \Eprint {https://arxiv.org/abs/2001.02672} {arXiv:2001.02672
  [hep-ph]} \BibitemShut {NoStop}%
\end{thebibliography}%

\end{document}